\documentclass[12pt]{article}
\usepackage{latexsym}
\usepackage{amsmath,,calrsfs}
\usepackage{amsfonts}
\usepackage{amssymb}
\usepackage{amscd}
\usepackage{bbm}
\usepackage{fancybox}
\usepackage{cite}
\usepackage{amsmath,amsfonts,amsbsy}
\usepackage{pstricks,pst-node}
\usepackage[small,bf,hang]{caption2}
\usepackage{graphicx,xcolor}
\usepackage{epsfig}
\usepackage{psfrag}
\usepackage{comment}
\usepackage{appendix}

\usepackage{float}

\psset{unit=1.3cm,linewidth=.5pt,radius=.2}  % controls the size of diagrams

\usepackage{multirow}                     % tables cells spanning multiple rows
\usepackage{float}                          % to force floaters to stay Here
\usepackage{lscape}                         % landscape laid out pages
\usepackage{bm}

\newcommand{\beq}{\begin{equation}}
\newcommand{\eeq}{\end{equation}}
\newcommand{\bt}{\begin{tabular}}
\newcommand{\et}{\end{tabular}}
\newcommand{\bc}{\begin{center}}
\newcommand{\ec}{\end{center}}

\newcommand{\be}{\begin{equation}}
\newcommand{\ee}{\end{equation}}
\newcommand{\bea}{\begin{eqnarray}}
\newcommand{\eea}{\end{eqnarray}}
\newcommand{\ba}{\begin{array}}
\newcommand{\ea}{\end{array}}

\def\bbox{{\,\lower0.9pt\vbox{\hrule \hbox{\vrule height 0.2 cm
\hskip 0.2 cm \vrule height 0.2 cm}\hrule}\,}}
\newcommand{\dsl}{\pa \kern-0.5em /}

\def\NN{\mathcal{N}}
\def\MM{\mathcal{M}}
\def\EE{\mathcal{E}}
\def\AA{\mathcal{A}}

\makeatletter \@addtoreset{equation}{section} \makeatother

\def\slashchar#1{\setbox0=\hbox{$#1$}           % set a box for #1
   \dimen0=\wd0                                 % and get its size
   \setbox1=\hbox{/} \dimen1=\wd1               % get size of /
   \ifdim\dimen0>\dimen1                        % #1 is bigger
      \rlap{\hbox to \dimen0{\hfil/\hfil}}      % so center / in box
      #1                                        % and print #1
   \else                                        % / is bigger
      \rlap{\hbox to \dimen1{\hfil$#1$\hfil}}   % so center #1
      /                                         % and print /
   \fi}

\date{}
\begin{document}

\begin{titlepage}%1

\begin{center}

\vskip 1.5cm

{\Large \bf Weak Gravity and Causal Electrodynamics}
\smallskip

\vskip 1cm

{\bf  Jorge G.~Russo\,${}^{a,b}$ and  Paul K.~Townsend\,${}^c$} \\

\vskip 25pt

{\em $^a$  \hskip -.1truecm
\em Instituci\'o Catalana de Recerca i Estudis Avan\c{c}ats (ICREA),\\
Pg. Lluis Companys, 23, 08010 Barcelona, Spain.
 \vskip 5pt }

\vskip .4truecm

{\em $^b$  \hskip -.1truecm
\em Departament de F\' \i sica Qu\` antica i Astrof\'\i sica and Institut de Ci\`encies del Cosmos,\\ 
Universitat de Barcelona, Mart\'i Franqu\`es, 1, 08028
Barcelona, Spain.
 \vskip 5pt }
 
 \vskip .4truecm

{\em $^c$ \hskip -.1truecm
\em  Department of Applied Mathematics and Theoretical Physics,\\ Centre for Mathematical Sciences, University of Cambridge,\\
Wilberforce Road, Cambridge, CB3 0WA, U.K.\vskip 5pt }

\hskip 1cm

\noindent {\it e-mail:}  {\texttt  jorge.russo@icrea.cat, pkt10@cam.ac.uk}

\end{center}

\vskip 0.5cm
\begin{center} {\bf ABSTRACT}\\[3ex]
\end{center}

For generic theories of non-linear electrodynamics (NLED), spherically-symmetric extreme charged black-hole solutions of the Einstein-NLED equations have mass and entropy functions of charge that are restricted by NLED causality. Extending previous results on these restrictions, we show that both mass and entropy are super-additive functions for both flat and anti-de Sitter asymptotics, and we explore implications for ``weak gravity'' conjectures. In particular we show that there is always a small-charge low-entropy extreme black hole that could discharge large-charge extreme black holes consistent with the laws of thermodynamics, and (for the asymptotically-flat case) that any two extreme black holes with same-sign charges repel at large distances.

%For all causal theories of non-linear electrodynamics (NLED) the mass of a spherically-symmetric, and asymptotically-flat,  extreme charged black-hole solution of the Einstein-NLED equations has recently been shown to be a super-additive function of the charge. We show here that the semi-classical entropy of an extreme black hole has the same property, and that these results for mass and entropy also hold for Anti-de Sitter asymptotics. We then show how these results imply a natural interpretation, in the Einstein-NLED context, of the ``weak gravity'' and ``repulsive force'' conjectures. 

\vfill

\end{titlepage}
\tableofcontents

%%%%%%%%%%%%%%%%%%%%%%%%%%%%%%%%%%%%%%%%%%%
%%%%%%%%%%%%%%%%%%%%%%%%%%%%%%%%%%%%%%%%%%%
%%%%%%%%%%%%%%%%%%%%%%%%%%%%%%%%%%%%%%%%%%%%%%%
\section{Introduction}
\setcounter{equation}{0}

The essence of the Weak Gravity Conjecture (WGC) \cite{Arkani-Hamed:2006emk} is that there should be some mechanism by which ``extreme''  black holes can discharge.
In the context of the Reissner-Nordstr\"om (RN) family of charged black-hole solutions of the Einstein-Maxwell equations, with ADM mass  $M$ and electric/magnetic charges $(q_e,q_m)$,  the extreme black holes are those with the lowest mass $M_{\rm ext}$ at fixed charge $Q= \sqrt{q_e^2 + q_m^2}$, and all extreme RN black holes have the same mass-to-charge ratio: 
\be\label{RN-mc}
M^{\rm RN}_{\rm ext}=\sqrt{\frac{4\pi}{G}}\, Q\, , 
\ee
where $G$ is Newton's constant. In order for their discharge to be possible there must exist a `particle'  with a  lower mass-to-charge ratio  (e.g. the electron for electric charge).  

However, if we allow for  higher-dimension corrections to the Einstein-Maxwell action arising from UV degrees of freedom of a quantum gravity theory that have been ``integrated out''  then there are corrections to the black hole entropy at fixed $M$ and  $Q$. Cheung et al. have argued that these corrections must not decrease the entropy, and that this requires the extreme mass-to-charge ratio $M_{\rm ext}/Q$ to be a monotonic increasing function of $Q$, which makes it energetically possible for an extreme black hole to discharge by emission of a lower-charge extreme black hole \cite{Cheung:2018cwt}. Such a decay is not possible classically because it would violate Hawking's no-bifurcation theorem \cite{Hawking:1971vc} but there could be some semi-classical effect (perhaps analogous to the Schwinger mechanism for particle-pair production in an external electric field) that makes it possible. 

However, these EFT results are limited to small corrections to the Einstein-Maxwell action because higher-dimension corrections are typically higher-derivative too, and  the expansion is therefore self-consistent only in a perturbative context. It would be possible to replace Maxwell in the Einstein-Maxwell theory by a generic theory of  nonlinear electrodynamics (NLED) defined by  a Lorentz scalar Lagrangian function $L(F)$ of the Maxwell 2-form field-strength $F=dA$. Since the Einstein-NLED equations are (like the Einstein-Maxwell equations) second order PDE's, they could be viewed  as the equations of a zeroth-order approximation to  a `resummed' perturbation expansion of the effective action in which all higher-dimension corrections are also higher-derivative; those that are not higher-derivative now appear as terms in the weak-field expansion of $L(F)$, with Maxwell as the weak-field limit. This new viewpoint could be consistent with an EFT interpretation if there are two separate scales.  

The above considerations motivate a separate study of the WGC, and related issues, for black-hole solutions of the Einstein-NLED equations. In contrast to RN black holes the extreme mass-to-charge ratio $M_{\rm ext}/Q$ is no longer constant, and for causal NLED theories it is a monotonic increasing function of $Q$ \cite{Abe:2025vdj}. A simpler (Hamiltonian) proof of this result can be found in \cite{Russo:2026vnj}, along with an explanation of why this implies super-additivity of $M_{\rm ext}(Q)$, which is the mathematical statement that the `decay' of an extreme black hole of charge $Q$ into multiple ``daughters'' (lower-charge extreme black holes) is {\sl energetically} possible: while the sum of the charges of the `daughters' must equal $Q$ by charge conservation, the sum of their masses is less than that of the initial charge-$Q$ extreme black hole. Thus, causality becomes the basic principle underlying ``weak gravity'' properties in this new Einstein-NLED context.

Although super-additivity of the mass function $M_{\rm ext}(Q)$ makes extreme black-hole decay {\sl energetically} possible, there remains the question of its consistency with the laws of thermodynamics. To address this issue we explore here properties of the event-horizon area function
$\AA_{\rm ext}(Q)$, which determines the entropy function $S_{\rm ext}(Q)$ for extreme black-holes via the Bekenstein-Hawking formula; in this case
\begin{equation}\label{BHE}
S_{\rm ext}(Q)\, =\, \frac{\AA_{\rm ext}(Q)}{4G\hbar}  \, . \end{equation} 
We show, for all causal NLED, that the ratio 
$S_{\rm ext}/Q$ is another monotonic increasing function of $Q$, which implies super-additivity of $S_{\rm ext}(Q)$. This is not surprising for large $Q$ because then $S_{\rm ext}/Q\sim Q$, which is manifestly monotonic increasing, but NLED causality is needed for super-additivity when $Q$ is small enough for the NLED interactions to be strong near the event horizon.

An immediate implication of this result for extreme black-hole decay is that the initial entropy is greater than the sum of the entropies of the extreme black-hole daughters. This does not, by itself, imply a violation of the 2nd law of thermodynamics because the ``missing'' entropy $\Delta S$ could be supplied by the ``excess'' energy $\Delta M$ released by the decay, but it is a strong constraint since the ``missing'' entropy scales like $Q^2$ for large $Q$ whereas the `excess'' mass scales like $Q$. We show, for example, that this prohibits fission of a large-charge extreme black hole into two large-charge daughters. However, the emission of a small-charge extreme black hole from a large-charge extreme black hole is compatible with the laws of thermodynamics if the latter absorbs some fraction of the ``excess'' energy; a very small fraction in the example we give. The initial large-charge extreme black hole is thereby converted into a near-extremal black hole with reduced (but still large) charge; its increased horizon area accounts for the ``missing'' entropy, and its Hawking temperature is in accord with the first law applied to this process\footnote{A derivation of the 1st law for Einstein-NLED black holes can be found in \cite{Rasheed:1997ns}.}. 

A close cousin to the WGC is the Repulsive Force Conjecture (RFC); a discussion of it can be found in \cite{Harlow:2022ich}. Essentially, it is the statement that the `particle' allowing extreme black holes to discharge (which exists according to the WGC) is self-repulsive. Since the WGC `particle' in the Einstein-NLED context is some other extreme black hole, the natural interpretation of the RFC conjecture in this context is that the long-range force between two extreme black holes with same-sign charges is repulsive. We show 
that this is true for all causal NLED.

An additional aim of this paper is to generalise the computations of \cite{Russo:2026vnj}, and our
new results for extreme black-hole entropy, to allow for a cosmological constant\footnote{See \cite{Cremonini:2019wdk} for an AdS extension of the results of \cite{Cheung:2018cwt}.} $\Lambda$. For some purposes, it is convenient to trade $\Lambda$ for a constant vacuum energy density 
$\rho$,  or a radius of curvature $\ell$: 
\begin{equation}\label{ccrels}
\Lambda = (8\pi G)\rho = \pm\  3\ell^{-2}\, , 
\end{equation}
where the sign in the second equality is the sign 
of $\Lambda$. It turns out that the super-additivity properties of both the mass and entropy 
of extreme black holes continue to hold for $\Lambda<0$; i.e. for extreme black hole spacetimes that are asymptotic to Anti-de Sitter (AdS) spacetime. Consequently, many of our results for $\Lambda=0$ also apply for $\Lambda<0$. Some may also apply for $\Lambda>0$ but this case is very different and is not discussed here, except for the topic of causality constraints on the number of Killing horizons. 

Our starting point is the general spherically-symmetric 4-metric. As solutions of the Einstein-NLED equations, these metrics are necessarily static by Birkhoff's theorem\footnote{There are exceptions for $\Lambda>0$ \cite{Schleich:2009uj}.}, which implies the existence of a timelike Killing vector field. A necessary preamble to any discussion of general properties of spherically-symmetric spacetimes is therefore a determination of the possible Killing horizons, in particular their number $N$. It is known that NLED causality implies $N\le 2$ for asymptotically-flat spacetimes \cite{Hale:2025ezt}. A more general proof can be found in \cite{Russo:2026vnj} and in the Appendix we give a much simpler general proof that applies equally to asymptotically-AdS spacetimes. For asymptotically-dS spacetimes the analogs of the RN solutions have an additional cosmological horizon, so $N=3$ is possible. Here we show (in the Appendix) that $N=3$ is also maximal for causal NLED; i.e. $N\le3$ for asymptotically-dS spacetimes. 

We begin with a preliminary section to recall basic facts about NLED theories in the Hamiltonian formulation, the restrictions imposed by NLED causality on Einstein-NLED black holes, and an illustration of them using the Born-Infeld theory \cite{Born:1934gh}.

%%%%%%%%%%%%%%%%%%%%%%%%%%%%%%%%%%%%%%%%%%
%%%%%%%%%%%%%%%%%%%%%%%%%%%%%%%%%%%%%%%%%
%%%%%%%%%%%%%%%%%%%%%%%%%%%%%%%%%%%%%%%%%%%
\section{Preliminaries}\label{sec:prelim}

NLED theories of the type discussed here can be defined  by a scalar Lagrangian $L(E,B)$ that can be written as a function $L(S,P)$ of the scalar and pseudoscalar Lorentz invariants $(S,P)$ quadratic in  electric and magnetic fields $(E,B)$. The parameters that determine  $L$  can be separated into some number of dimensionless parameters and one parameter $T$ with dimensions of energy density, which we call the ``Born tension";  it sets the scale at which NLED interactions first become important.  We assume that there is a weak-field expansion in powers of $1/T$, with the Maxwell Lagrangian $L_{\rm Max}=S$ as the leading term; the normalisation corresponds to a choice of unit {\it in vacuo} speed of light. The Lagrangian formulation has the advantage that the necessary and sufficient conditions  required for $L(S,P)$ to define a causal NLED are known explicitly \cite{Schellstede:2016zue}; see also 
\cite{Russo:2024kto}.

However, we mostly use here an equivalent formulation based on the NLED Hamiltonian $H(D,B)$, related to $L$ by Legendre transform; $D$ is the Legendre dual to the electric field $E$. We again have a weak-field expansion in powers of $1/T$, with $H_{\rm Max}=s$ (the free-field energy density) as the leading term. Generically, $H=H({\rm x,y,z})$, where $\{ {\rm x, y, z}\}$ are three independent rotation-scalars quadratic in $(D,B)$ (and $s={\rm x} + {\rm y}$ for the basis chosen in \cite{Russo:2026vnj}) but the derivatives of $H$ with respect to them must satisfy a particular algebraic relation in order for $H$ to define a Lorentz invariant theory (see \cite{Mezincescu:2023zny} for details). 
Despite this complication, there are some advantages to the Hamiltonian formulation. 

One advantage is that it simplifies the implications for black holes of conditions on the NLED stress-energy tensor, which can be expressed in terms of $H(D,B)$ and its derivatives; for example, its trace $\Theta$ (taken with the Lorentzian signature spacetime metric) is given by \cite{Mezincescu:2023zny}
\begin{equation}
   \Theta = 4(W-H) \, , 
\end{equation}
 where\footnote{We use $D=D^i\partial_i$ and $B=B^i\partial_i$ for arbitrary space coordinates 
 $\left\{x^i; i=1,2,3\right\}$.}
\begin{equation}
    W= \frac12 \left( D^i\frac{\partial H}{\partial D^i} + B^i\frac{\partial H}{\partial B^i}\right) \ 
    \equiv \ {\rm x}H_{\rm x} + {\rm y}H_{\rm y} + {\rm z}H_{\rm z}\, . 
\end{equation}

Both the Dominant Energy Condition (DEC) and the Strong Energy Condition (SEC) can also be expressed in terms of $H$ and $W$. They are, respectively, 
\begin{equation}\label{DC/SC}
H\ge W\, , \qquad  H \le 2W\, .
\end{equation}
The first of these, the DEC, is equivalent to 
$\Theta\le0$ and is therefore saturated for conformal 
NLED, e.g. Maxwell. We have shown in \cite{Russo:2024xnh} that the DEC and SEC are satisfied by any causal NLED theory (with a weak-field expansion); the DEC and the SEC are therefore necessary conditions for causality\footnote{As pointed out in \cite{Russo:2024xnh}, this implies, by a theorem of Hawking and Penrose, that all black-hole solutions of the Einstein-NLED equations for any causal NLED have a singularity behind the event horizon. An explicit proof for general spherically symmetric black holes was given in \cite{Russo:2026vnj}. The regular Einstein-NLED black holes studied in the literature are all for some acausal NLED theory.}. Actually, the {\sl strict} version of the SEC inequality, which we refer to as the sSEC, is necessary for causality. This was proved for self-dual NLED in \cite{Russo:2026vnj} but is true in general, as we show in an Appendix. 

Another advantage of the Hamiltonian formulation is that it allows us to include, with few complications, black holes with arbitrary electric and magnetic charges $(q_e,q_m)$. This is partly because both $D$ and $B$, which are the fields sourced by electric and magnetic charges, are divergence-free in the absence of sources, whereas $E$ is not. In the black-hole context this fixes the dependence of the three rotation scalars on the radial distance $r$ from the centre of spherical symmetry:
\begin{equation}\label{stor}
  {\rm x} = \frac{q_e^2}{2r^4} \, , \qquad  {\rm y} = \frac{q_m^2}{2r^4}\, , \qquad {\rm z} = \frac{q_eq_m}{r^4}\, . 
\end{equation}
As a consequence one finds that 
\begin{equation}
    r {\rm H}'(r) = - 4{\rm W}(r)\, , 
\end{equation}
where ${\rm W}(r)$ is the function of $r$ found from $W$ in the same way that ${\rm H}(r)$ is found from $H$. Using this result we can now rewrite the DEC and sSEC
conditions of \eqref{DC/SC} as the following causality conditions on ${\rm H}(r)$:
\begin{equation}\label{boxed}
\begin{aligned} 
{\rm DEC:} && \  r{\rm H}' +4{\rm H} \ge0\, ,  \\
 {\rm  sSEC:} && \ r{\rm H}' + 2{\rm H} < 0\, . 
\end{aligned}
\end{equation}
The first of these is the condition $\Theta(r)\le0$, where $\Theta(r) := 4[{\rm W}(r) - {\rm H}(r)]$; this is saturated by RN black holes. Both inequalities are obviously saturated in the $r\to\infty$ limit because ${\rm H}(r)\to 0$ in this limit, but the SEC inequality cannot be saturated for any finite $r$ (for reasons explained in the Appendix) and this is why the sSEC is a stronger constraint (due to causality) than the SEC.

 So far we have assumed only a static spherically-symmetric spacetime with a radial coordinate $r$ representing distance from the centre of symmetry. 
Metrics of this form that solve the Einstein-NLED equations for black-hole function ${\rm H}(r)$ are 
determined by a function $f(r)$ defined for 
$r>0$:
\begin{equation}\label{metric}
    ds^2 = - f(r)\, dt^2 + f^{-1}(r)\, dr^2 + r^2 d\Omega^2\, ,   
\end{equation}
where $d\Omega^2$ is the $SO(3)$-invariant metric on the unit 2-sphere. Allowing for a possible non-zero cosmological constant $\Lambda$ (equivalently a non-zero vacuum energy density $\rho$) of either sign, the  Einstein field equations imply that 
\begin{equation}\label{f}
    f(r) = 1- \frac{2G \MM(r)}{r} - \frac{8\pi G\rho}{3} r^2 \, , 
\end{equation}
where the ``mass function'' $\MM(r)$ is such that 
\begin{equation}\label{MFeq}
    \MM'(r) = 4\pi r^2{\rm H}(r) \, . 
\end{equation}

The general solution \eqref{MFeq} for $\MM$ is
\begin{equation}\label{MF2}
   \MM(r) = M  - \EE(r)  \, ,    
   \end{equation}
   where the integration constant $M$ is the ADM mass for $\rho=0$,  and
   \begin{equation}\label{EEdef}
   \EE(r) =  4\pi \int_r^\infty \!  \left[\lambda^2 {\rm H}(\lambda)\right]d\lambda  \, ,  
 \end{equation}
which is the electromagnetic energy outside a sphere of radius $r$. It was noticed in \cite{Hale:2025ezt} that the SEC is equivalent, in this black-hole context, to $\EE''(r) \ge0$. The sSEC is similarly equivalent to $\EE''(r)>0$ (for finite $r$).  

To summarise: the causality conditions that we use in the following sections are the equations of \eqref{boxed}, which are equivalent to 
\begin{equation}\label{wfC}
  \Theta(r) =  -\left[r{\rm H}' +4{\rm H}\right] \le 0  \qquad \qquad ({\rm DEC}), 
\end{equation}
and 
\begin{equation}\label{sfC}
\EE''(r) = -4\pi r \left[ r {\rm H}'(r) + 2{\rm H}(r)\right] >0 \qquad \qquad ({\rm sSEC}).
\end{equation}
Notice that since ${\rm H}(r)$ is non-negative, this inequality implies that ${\rm H}'(r)<0$. We also
record here that the pair of inequalities on $\Theta(r)$ and $\EE''(r)$ 
imply the following `sandwich' inequality:
\be\label{sand}
2{\rm H} < - r{\rm H}' \le  4 {\rm H} \, . 
\ee

Finally, we recall from \cite{Russo:2026vnj} that there are four ``types'' of Einstein-NLED black hole for causal NLED, which are distinguished by the behaviour of the function ${\rm H}(r)$ near $r=0$. A simple way to arrive at this classification is to assume, initially, that the leading singularity as $r\to0$ is a power of $r$:
\be 
{\rm H}(r) \sim \frac{1}{r^{4\nu}}\, , \qquad \frac12 \le  \nu \le 1\, . 
\ee
The restriction on the range of the power-index $\nu$ comes from causality, and the four ``types'' arise from the following division of this range:
\be
\begin{array}{ccc }
 \nu= 1    && {\rm Maxwell-type} \\
  1> \nu \ge \frac34    && {\rm Intermediate-type\ I} \\
  \frac34> \nu >\frac12 && {\rm Intermediate-type\ II} \\
  \nu=\frac12 && {\rm Born-Infeld-type} 
\end{array}
\ee
We refer to \cite{Russo:2026vnj} for a definition of these ``types'' that does {\sl not} require a power-law assumption for the small-$r$ behaviour. 

With the exception of the Einstein-Maxwell RN black holes, we shall not consider ``Maxwell-type'' black holes here; they require NLED theories that interpolate between Maxwell at weak coupling and ModMax \cite{Bandos:2020jsw} at strong coupling. 
The main distinction between the two ``Intermediate'' types is that for Type II (like BI) the total electromagnetic energy is finite.  

The ``Born-Infeld-type'' includes all Born-Infeld black holes, which we shall use here (as a representative of this type) to illustrate some of our results. This is partly because it is an important special case. In particular, it is self-dual because its Hamiltonian can be written as a function $H_{\rm BI}(s,p)$, where $p$ is the magnitude of the field momentum density. However, as $p=0$ for spherically-symmetric black holes, $H_{\rm BI}$ reduces to the function 
\begin{equation}
    H(s) := H_{\rm BI}(s,0) = \sqrt{T^2+2Ts}-T\, . 
\end{equation}
This yields, since $2s= Q^2/r^4$,  
\begin{equation}\label{BH-BI}
{\rm H}_{\rm BI}(r)=T\left\{\sqrt{1+\frac{Q^2}{T\, r^4}}-1\right\}\quad \xrightarrow{T\to\infty}\quad  {\rm H}_{\rm Max}(r) = \frac{Q^2}{2r^4}\, .
\end{equation}
When this is used in the expressions of \eqref{wfC} and \eqref{sfC},  respectively, one finds that 
\begin{equation}
    \Theta_{\rm BI}(r) = - \frac{2{\rm H}^2_{\rm BI}(r)}{T+ {\rm H}_{\rm BI}(r)}\, < 0\, , \qquad 
    \EE''(r) = \frac{8\pi r\,  T {\rm H}_{\rm BI}(r)}{T+ {\rm H}_{\rm BI}(r)}\ >0\, . 
\end{equation}
These inequalities are expected because Born-Infeld is a non-conformal causal NLED. We remark here, because it illustrates the additional causality condition discussed in the appendix, that 
\begin{equation}
\left(\frac{\EE''_{\rm BI}(r)}{4\pi r}\right)' = 
\frac{2T^2 {\rm H}_{\rm BI}'(r)}{\left[(T+ {\rm H}_{\rm BI}(r)\right]^2} \ < 0\, ,
\end{equation}
where the inequality follows from the fact, noted above, that ${\rm H}'(r)<0$.

%%%%%%%%%%%%%%%%%%%%%%%%%%%%%%%%%%%%%%%%%%%%
%%%%%%%%%%%%%%%%%%%%%%%%%%%%%%%%%%%%%%%%%
%%%%%%%%%%%%%%%%%%%%%%%%%%%%%%%%%%%%%%%%%
\section{Monotonicities in $Q$}\label{sec:mono}

Since $H$ depends on the three rotation-scalars $\{{\rm x,y,z}\}$ the ``black-hole function'' ${\rm H}(r)$, obtained from the expressions of \eqref{stor} for these three variables, will also depend on the charges $(q_e,q_m)$. It is convenient to introduce an angle $\vartheta$ by setting 
\begin{equation} 
(q_e,q_m) = Q(\cos\vartheta, \sin\vartheta)\, , 
\end{equation}
in which case all three of the rotation-scalar variables of \eqref{stor} are products of $Q^2/r^4$ with a dimensionless periodic function of $\vartheta$. Thus, ${\rm H}(r)$ will now be a function of $Q$ and the (duality) angle $\vartheta$ (although it will be independent of $\vartheta$ for the special case of self-dual NLED), and the $Q$-dependence of ${\rm H}(r)$ is related (on dimensional grounds) to its $r$-dependence such that \cite{Russo:2026vnj}, 
\begin{equation}\label{QdQ-id}
Q\partial_Q {\rm H}(r) \equiv  
-\frac12 r{\rm H}'(r)\, . 
\end{equation}
Using this identity in \eqref{EEdef} we have 
\begin{eqnarray}\label{AdS1}
Q\partial_Q \EE(r)  &=&  -2\pi \int_r^\infty \lambda ^3 {\rm H}' (\lambda) d\lambda \, . 
\end{eqnarray}
We shall need this formula for various monotonicity results to follow.

%%%%%%%%%%%%%%%%%%%%%%%%%%%%%%%%%%%%%
%%%%%%%%%%%%%%%%%%%%%%%%%%%%%%%%%%%%%%%
\subsection{Extremal mass-to-charge ratio}\label{subsec:mu}

Let $r_h$ be the event horizon radius for an extreme  charged black hole. It solves the Killing-horizon equation $f(r)=0$ for $r>0$. 
This yields the following equation for the extreme black-hole mass:
\begin{equation}\label{Mext}
    M_{\rm ext}= \frac{r_h}{2G} + \EE(r_h) - \frac{4\pi \rho}{3} r_h^3\, .  
\end{equation}
By definition,  the Cauchy horizon of an extreme charged black hole coincides with its event horizon ($r_\pm = r_h$). This implies that $r=r_h$ is a double zero of $f(r)=0$, and hence also a solution of $f'(r)=0$, which gives us the following ``extremality equation'' for $r_h$: 
\begin{equation}
   1= -2G\left[\EE'(r_h) - (4\pi\rho) r_h^2\right] \, . 
\end{equation}
This is equivalent to 
\begin{equation}\label{exteq}
   \frac{1}{2G} = 4\pi r_h^2\left[ {\rm H}(r_h) + \rho\right]\, . 
\end{equation}
The solution for $r_h$ of this equation determines it  as a function of $Q$, because of the $Q$-dependence of ${\rm H}(r)$ implied by  the relation \eqref{QdQ-id}. Thus,  the pair of equations \eqref{Mext} and \eqref{exteq} determine the two functions $M_{\rm ext}(Q)$ and $r_h(Q)$. 

However, because of the extremality equation, a variation of $r_h$ due to a variation in $Q$ has no first-order effect on $M_{\rm ext}(Q)$, so the only contribution to the derivative of $M_{\rm ext}(Q)$ comes from the implicit dependence of $\EE(r)$ on $Q$ via the Q-dependence of ${\rm H}(r)$: 
\begin{equation}\label{muderiv}
Q\frac{dM_{\rm ext}}{dQ} =  Q\partial_Q \EE(r_h)
\equiv -2\pi\int_{r_h}^\infty \left[r^3{\rm H}'(r)\right] dr\, ,
\end{equation}
where we have used \eqref{AdS1}. 
We shall also need an analogous  expression for the extremal mass-to-charge ratio. As in \cite{Russo:2026vnj}, we shall consider the following dimensionless function proportional to this ratio:
\begin{equation}\label{mudef}
    \mu(Q) = \sqrt{\frac{G}{4\pi}} \frac{M_{\rm ext}}{Q}\, . 
\end{equation}
The normalisation has been chosen such that $\mu=1$ for the asymptotically-flat extreme RN black hole.  It follows from \eqref{muderiv} that
\begin{equation}\label{muderiv2}
\sqrt{\frac{4\pi}{G}}\,   Q^2 \frac{d\mu}{dQ } =  Q\partial_Q \EE(r_h)  -  M_{\rm ext}\, . 
\end{equation}

We now aim to simplify the expression of \eqref{Mext}  for  $M_{\rm ext}$. From the extremality equation \eqref{exteq} we have (after multiplying both sides by $r_h$)
\begin{equation}\label{extremality2}
\frac{r_h}{2G} - (4\pi \rho)r_h^3 = 4\pi r_h^3 {\rm H}(r_h)  = -4\pi \int_{r_h}^\infty \! \left[r^3 {\rm H} (r) \right]' dr\, , 
\end{equation}
where the second equality follows from the fact that ${\rm H}(r) \sim 1/r^4$ as $r\to\infty$. Now, 
\begin{eqnarray} 
-4\pi \int_{r_h}^\infty \! \left[r^3 {\rm H} (r) \right]' dr &=&  -3\EE(r_h) -4\pi \int_{r_h}^\infty r^2 \left[r{\rm H}'(r)\right] dr  \nonumber \\
&=&  -3\EE(r) + 2Q\partial_Q\EE(r_h)\, , 
\end{eqnarray}
where the second equality follows from \eqref{AdS1}. We may use this in \eqref{extremality2} to get the equation
\begin{equation}
\frac{r_h}{2G} = -3\EE(r_h) + 2Q\partial_Q\EE(r_h) + (4\pi\rho) r_h^3\, , 
\end{equation}
and using this in \eqref{Mext} we arrive at the following equivalent expression for the extremal mass:
\begin{equation}
M_{\rm ext} = 2\left(Q\partial_Q -1\right) \EE(r_h) + \frac{8\pi\rho}{3} r_h^3\, .   
\end{equation}
This result allows us to rewrite  \eqref{muderiv2}  as
\begin{eqnarray}
\sqrt{\frac{4\pi}{G}}\,   Q^2 \frac{d\mu}{dQ }   &=&  \left(2-Q\partial_Q\right)\EE(r_h) - \frac{8\pi \rho}{3} r_h^3  \nonumber \\
&=& 4\pi\int_{r_h}^\infty \left[2{\rm H}(r) + \frac12 r{\rm H}'(r)\right] dr - \frac{8\pi \rho}{3} r_h^3 \, , 
\end{eqnarray}
where the second equality uses \eqref{AdS1}. Using
the expression of \eqref{wfC} for $\Theta(r)$, we can rewrite this equation as 
\begin{equation}\label{dmudQ}
   \sqrt{\frac{4\pi}{G}}\,   Q^2 \frac{d\mu}{dQ } =
   - 2\pi \int_{r_h}^\infty r^2 \Theta(r) dr - \frac{8\pi \rho}{3} r_h^3\, . 
\end{equation}
This generalises to arbitrary $\rho$ the result of \cite{Abe:2025vdj} for $\rho=0$, which was confirmed in \cite{Russo:2026vnj} by a version of the above method. Since $\Theta\le0$ is a causality condition we conclude that  causality requires 
\begin{equation}
\frac{d\mu}{dQ}\, \ge\,  0  \qquad \qquad (\rho\le0), 
\end{equation}
with equality only for conformal NLED  and $\rho=0$; otherwise $\mu(Q)$ is a monotonic increasing function of $Q$. As observed in \cite{Russo:2026vnj}, this implies that the function $M_{\rm ext}(Q)$ is super-additive\footnote{This has been referred to as a "convexity-like" property in the literature, e.g. \cite{Aharony:2021mpc}.}: for any positive $Q_1$ and $Q_2$, 
\begin{equation}
M_{\rm ext}(Q_1+Q_2)>
M_{\rm ext}(Q_1)+M_{\rm ext}(Q_2)\ .
\end{equation}
This follows directly from the following lemma, which may be applied in other cases:
\bigskip

\noindent
{\bf Lemma}:  If $F(Q)$ is a smooth positive function of a {\sl positive} real variable $Q$ such that $F(Q)/Q$ is a monotonic increasing function of $Q$, then the function $F(Q)$ is superadditive: i.e.  for any positive $Q_1$ and $Q_2$, 
\begin{equation}
\Delta [F]:= F(Q_1 + Q_2) -  F(Q_1) - F(Q_2) \ > \ 0\, . 
\end{equation}
This follows from the observation that 
\begin{equation}\label{Deltadef}
\Delta [F]\equiv Q_1 \left[ \frac{F(Q_1+Q_2)}{Q_1+Q_2} - \frac{F(Q_1)}{Q_1} \right] + Q_2 \left[ \frac{F(Q_1+Q_2)}{Q_1+Q_2} - \frac{F(Q_2)}{Q_2} \right] \, , 
\end{equation}
and the fact that  both terms in square brackets on the right-hand side are positive  whenever $F(Q)/Q$ is monotonic increasing\footnote{The converse statement is false: if $f(x)$ is super-additive it does not follow that $f(x)/x$ is necessarily monotonic increasing.}.

\bigskip

Notice that the super-additivity of $M_{\rm ext}(Q)$ is saturated as $Q\to\infty$ when $\rho=0$:
\begin{equation}\label{available}
 Q\to\infty\quad \Rightarrow\quad   \Delta[M_{\rm ext}] \to 0 \qquad (\rho=0). 
\end{equation}
In contrast, for $\rho<0$ the super-additivity of $M_{\rm ext}(Q)$ is not saturated for large $Q$ because, as we show in the following section, $M_{\rm ext}/Q\sim \sqrt{Q}$.

%%%%%%%%%%%%%%%%%%%%%%%%%%%%%%%%%%%%%%%%%%%
%%%%%%%%%%%%%%%%%%%%%%%%%%%%%%%%%%%%%%%
\subsection{Extreme black-hole entropy}\label{sec:horizonradius}

In \cite{Russo:2026vnj} we showed, for $\rho=0$, that the ratio $r_h/Q$ is monotonic increasing for all causal NLED. We begin by summarising the calculation leading to this conclusion but now allowing for a non-zero vacuum energy density, and hence AdS or dS asymptotics. 

Taking the derivative with respect to $Q$ of the extremality  equation \eqref{exteq} yields the relation 
\begin{equation}
\label{radio}
\left[ r_h {\rm H}'(r_h) + 2{\rm H}(r_h) + 2\rho\right] \frac{dr_h}{dQ} = \frac12 r_h {\rm H}'(r_h) \left(\frac{r_h}{Q}\right) \, , 
\end{equation}
where \eqref{QdQ-id} has been used to get the right-hand side. 
For $\rho=0$, this reproduces the result of  \cite{Russo:2026vnj}.
An equivalent formula is
\begin{equation}\label{drhdQ}
Q  \frac{dr_h}{dQ}=  \frac{ r_h \left[\EE''(r_h) - 2\pi r_h\Theta(r_h)\right]}{ \EE''(r_h) - (8\pi\rho)r_h}\, . 
\end{equation}
Using the fact that causality requires both $\Theta(r)\le0$ and $\EE''(r)>0$, we see that the numerator is {\sl strictly} positive (for finite $r$). The denominator is also positive when $\rho\le 0$. Therefore $r_h(Q)$ is a monotonic increasing function of $Q$ for $\rho\le 0$. 

Let us now consider the ratio $r_h/Q$. Using \eqref{nueq} we find that 
\begin{equation}\label{nueq}
Q\frac{d}{dQ}\big[\ln(r_h/Q)\big] =\frac{2\pi r_h\left[4\rho -\Theta(r_h)\right]}{\EE''(r_h) - (8\pi\rho)r_h}\, . 
\end{equation}
For $\rho=0$ this is the result found in  \cite{Russo:2026vnj} and it implies that 
$r_h/Q$ is a monotonic increasing function of $Q$ (and hence that $r_h(Q)$ is super-additive in addition to being a monotonic increasing function). However, this result does {\sl not} apply for
$\rho<0$; in this case the denominator of \eqref{nueq} is again strictly positive\footnote{It is also positive for $\rho>0$ when $r<r_c$, where $r=r_c$ is the cosmological horizon, but we pass over this here.}, but the numerator may have either sign. In fact, $r_h(Q)/Q$ is a monotonic increasing function of $Q$ when $\rho<0$ only if $Q$ is sufficiently small. It is monotonic {\sl decreasing} for sufficiently large $Q$ because (as we shall show in the following section) $r_h(Q) \sim Q^\frac12$ for large $Q$. 

The most obvious physical significance of the function $r_h(Q)$ is that its square is proportional to the area of the extreme black-hole horizon 
\begin{equation}
    \AA_{\rm ext} = 4\pi r_h^2\, ,
\end{equation}
which is proportional to the Bekenstein-Hawking entropy. An obvious question is whether $\AA_{\rm ext}(Q)$ is a super-additive function. According to the Lemma, it will be if the ratio $\AA_{\rm ext}/Q$ is a monotonic increasing function of $Q$. Using \eqref{drhdQ} one finds the following remarkably simple result:
\begin{equation}\label{darea}
Q^2 \frac{d (\AA_{\rm ext}/Q)}{dQ} =
\frac{4\pi r_h}{G\left[\EE''(r_h) -  (8\pi \rho)r_h\right]}\, , 
\end{equation}
where we have used the extremality equation \eqref{exteq} to simplify the numerator. Therefore, the function $\AA_{\rm ext}(Q)$ is super-additive for non-positive vacuum energy:
\begin{equation}
   \Delta[\AA_{\rm ext}] >0 \qquad (\rho\le0)\, .
\end{equation}
This might be expected for $\rho=0$ because then  $\AA_{\rm ext}\sim Q^2$ for large $Q$, but this fact does not guarantee super-additivity for all $Q$. The strong-field causality condition $\EE''(r)>0$ is crucial to this property. 

For $\rho<0$, $\AA_{\rm ext}(Q)$ grows like $Q$ (as we show in the following section) and its super-additivity is therefore saturated in the large-$Q$ limit. However, the $\EE''(r_h)$ term dominates the $\rho$ term in the denominator of the expression of \eqref{darea} for small $r_h$, and its positivity is therefore again crucial.

%%%%%%%%%%%%%%%%%%%%%%%%%%%%%%%%%%%%%%%%%%%%
%%%%%%%%%%%%%%%%%%%%%%%%%%%%%%%%%%%%%%%%%%%%
%%%%%%%%%%%%%%%%%%%%%%%%%%%%%%%%%%%%%%%%%%%%
\section{Large-charge behaviour}\label{sec:largeQ}

In this section we determine the large charge $Q$ behavior of the mass $M_{\rm ext}(Q)$ and the entropy $S_{\rm ext}(Q)$.
It is convenient to separate the two cases\footnote{When $\rho>0$ there is a maximum charge
attained at the ultracold point; the de Sitter case is very different and will not be considered in this paper.}: $\rho=0$ and $\rho<0$.

%%%%%%%%%%%%%%%%%%%%%%%%%%%%%%%%%%%%%%%%%%%%%%%
%%%%%%%%%%%%%%%%%%%%%%%%%%%%%%%%%%%%%%%%%%%%%%
\subsection{Asymptotically-flat case: $\rho=0$}

Recall that $r_h$ is determined by the extremality condition of \eqref{exteq}. For $\rho=0$ this is 
\begin{equation}\label{extremality2}
1= (8\pi G) r_h^2 {\rm H}(r_h)\, . 
\end{equation}
We briefly consider first the implications for small $r_h$. The {\sl least} singular behaviour (allowed by causality) of ${\rm H}(r)$ as $r\to0$ is ${\rm H}\sim 1/r^2$ \cite{Russo:2026vnj}, and in this case \eqref{extremality2} gives no information about $Q$ in the $r_h\to0$ limit; these are the BI-type cases and we shall see below that $Q$ approaches a positive constant. In all other cases ${\rm H}(r)$ is more singular than $1/r^2$ as $r\to0$, but this is incompatible with \eqref{extremality2} unless $Q\to0$ too. Therefore, generically, $r_h\to 0$ requires $Q\to0$. 

For large $r_h$ we may use the weak-field expansion of ${\rm H}(r)$, which can be found from the 
weak-field expansion of $H({\rm x,y,z})$:
\begin{equation}
{\rm H}(r) = \frac{Q^2}{2r^4}\left\{ 1 -c \, \frac{Q^2}{4Tr^4}+\cdots\right\}\, , 
\end{equation}
where $c\geq 0$ by causality (and $c=1$ for Born-Infeld).  
Using this expansion in \eqref{extremality2} we find 
that
\begin{equation}\label{rhQ}
r_h(Q) = \sqrt{4\pi G}\, Q \left\{ 1-\frac{c}{2(8\pi G)^2T Q^2}+\cdots\right\}\, . 
\end{equation}
This establishes that large $r_h$ implies large $Q$. 
The converse is also true (large $Q$ implies large $r_h$) because the monotonicity of $r_h(Q)$ for $\rho=0$ implies that the inverse function $Q(r_h)$ is well-defined. Therefore, we may deduce large-$Q$ behaviour of functions associated to extreme black holes from their behaviour at large horizon radius $r_h$. For example, 
\begin{equation}\label{AAQlarge}
    \AA_{\rm ext} = (4\pi)^2 G Q^2 \left\{ 1-\frac{c}{(8\pi G)^2 TQ^2}+\cdots\right\}\, .
\end{equation}
We may similarly determine the large-$Q$ behaviour of $M_{\rm ext}(Q)$. First, we use the weak-field expansion of ${\rm H}(r)$ in the integral for $\EE(r_h)$; this is justified for large $r_h$ because the integral over $r$ is for $r\ge r_h$. 
This yields 
\be\label{EE-LQ}
\EE(r_h)= \sqrt{\frac{\pi}{G}}\,  Q \left\{ 1+ \frac{3 c}{10(8\pi G)^2T Q^2}+\cdots\right\}\, . 
\ee
This combines with the $r_h/(2G)$ term in $M_{\rm ext}(Q)$ to give 
\begin{equation}\label{Mext-LQ}
 M_{\rm ext}(r_h) = \sqrt{\frac{4\pi}{G}}\, Q 
 \left\{ 1- \frac{c}{10(8\pi G)^2T Q^2}+\cdots
 \right\}\, . 
\end{equation}

These large-$Q$ expansions are reliable when 
\be
\kappa(Q) := (8\pi G)^2 T Q^2 \ \gg \ 1\, . 
\ee 
As $\kappa$ decreases with decreasing $Q$ the NLED interactions become increasingly important; this serves to define what we mean by large-charge and small-charge: they correspond to the limits of large
$\kappa$ (and a reliable large-$Q$ expansion) and $\kappa \le 1$ (no reliable large-$Q$ expansion). An equivalent definition of $\kappa$ is 
\be\label{BIBG}
\sqrt{\kappa} \ = \ \frac{r^2_{\rm BI}}{\ell^2_{gB}}\, , 
\ee 
where we define the ``Born-Infeld radius'' $r_{\rm BI}$ and ``gravitational Born length'' $\ell_{gB}$ as follows:  
\be
r^2_{\rm BI}(Q) := \frac{Q}{\sqrt{T}}\, , \qquad \ell^2_{gB} := \frac{1}{8\pi GT}\, . 
\ee
This shows that $r_{\rm BI} \gg \ell_{gB}$ at weak-coupling/large-charge; i.e. for $\kappa\gg 1$.  To make sense of this, we remark that we have, {\sl in this limit}, 
\be 
\frac{r_h^2(Q)}{r_{\rm BI}^2(Q)} \ \approx \ \sqrt{\kappa} \ \gg \ 1\, , 
\ee
which tells us that the BI radius (at which the NLED interactions become strong) lies deep inside the interior of the (approximately RN) extreme black hole. If $Q$ is now decreased until $\kappa\sim 1$, we then have $r_{\rm BI} \sim \ell_{gB}$ and the NLED interactions can have a large effect on the horizon radius, and other properties of the extreme black hole, via their effect on the stress-energy tensor. 

%%%%%%%%%%%%%%%%%%%%%%%%%%%%%%%%%%%%%%%%%%%%%%
\subsubsection{Born-Infeld} 

Let us illustrate the above general large-$Q$ results using the Born-Infeld theory. In this case there is a simple exact expression for $r_h(Q)$:
\begin{equation}\label{BIcrit}
  r^{({\rm BI})}_h(Q)= \sqrt{4\pi G} \, \sqrt{Q^2- Q^2_{\rm cr}} \, , \qquad Q_{\rm cr} = \frac{1}{(8\pi G) \sqrt{T}}\, .
\end{equation}
This formula also illustrates the fact that extreme BI black holes exist only for $Q$ larger than a ``critical'' charge $Q_{\rm cr}$ \cite{deOliveira:1994in}. For $\AA_{\rm ext} :=4\pi r_h^2$ we have the even simpler exact result:
\begin{equation}\label{AABI}
   \AA^{\rm BI}_{\rm ext}(r_h) = (4\pi)^2 G\left(Q^2 - Q_{\rm cr}^2\right) \, =\, (4\pi)^2 G Q^2 -
   \frac{1}{4GT} \, . 
\end{equation}

Before looking at the large $Q$ limit, let us first look briefly at the $Q\to Q_{\rm cr}$ limit. We shall suppose that $Q-Q_{\rm cr} \ll Q_{\rm cr}$. In this case, we have 
\be
\frac{r^2_h(Q)}{r^2_{\rm BI}(Q)} \ \ll \ 8\pi G\sqrt{T}Q_{\rm cr} \equiv 1\, , 
\ee
which is the statement that the event horizon lies deep inside a large spherical region in which the NLED interactions are strong. A peculiarity of all BI-type NLED is that the normalized mass-to-charge 
ratio $\mu(Q)$ tends to a positive constant as $r_h\to 0$ or, equivalently, as $Q\to Q_{\rm cr}$.  For BI itself, 
\be
\lim_{Q\to Q_{\rm cr}}\mu^{\rm BI}(Q) \  \approx \ 0.87\, .  
\ee
This has implications for the scale at quantum effects become important, as they must in any $r_h\to0$ limit, but we postpone a discussion of this point to section \ref{sec:classicality}. 

As seen from \eqref{BIcrit} and \eqref{AABI}, the large-$Q$ expansions of $r_h(Q)$ and $\AA_{\rm ext}(Q)$ are immediate consequences of their exact expressions. The large-$Q$ expansion of $M_{\rm ext}$ is
\begin{equation}\label{flatMext}
M^{({\rm BI})}_{\rm ext}(Q) =\sqrt{\frac{4\pi}{G}}\, Q 
\left\{1-\frac{Q^2_{\rm cr}}{10\,  Q^2}+ \mathcal{O}\left(\frac{Q^4_{\rm cr}}{Q^4}\right)\right\}\ .
\end{equation}
The signs of the next-to leading terms in \eqref{AABI} and \eqref{flatMext} illustrate the fact, established in complete generality in \cite{Russo:2026vnj}, that causal NLED interactions {\sl reduce} both the mass and entropy of an extreme black hole at fixed charge $Q$. In particular, the reduction in mass at fixed $Q$ implies a reduced mass-to-charge ratio, and hence that $\mu(Q)\le 1$ with equality only in the $Q\to\infty$ limit.

%%%%%%%%%%%%%%%%%%%%%%%%%%%%%%%%%%%%%%%%%%%%%%
%%%%%%%%%%%%%%%%%%%%%%%%%%%%%%%%%%%%%%%%%%%%%
\subsection{Asymptotically-AdS case $\rho<0$}

We have seen that $\AA_{\rm ext}/Q$ is a monotonic increasing function of $Q$ not only for $\rho=0$ but also for $\rho<0$. This implies, since $\AA_{\rm ext}= 4\pi r_h^2$, that $r_h$ must increase with $Q$ at least as fast as $\sqrt{Q}$, and hence that $r_h\to\infty$ when $Q\to\infty$. The implications of this fact become clear upon consideration of the extremality equation \eqref{exteq}, which determines $r_h(Q)$. For $\rho<0$ this equation is
\begin{equation}
    (8\pi G)r_h^2 \left\{{\rm H}(r_h) - |\rho|\right\} =1\, . 
\end{equation} 
Since $r_h$ becomes large as $Q$ becomes large, this equation implies that ${\rm H}(r_h) \to |\rho|$ as $Q\to\infty$.  We now recall from section \ref{sec:prelim} that ${\rm H}(r_h)$ is the function $H({\rm x,y,z})$ with the rotation-scalars taking
their black-hole form as products of $Q^2/r_h^4$ with a dimensionless function of the angle $\vartheta$ (determined by the $q_e/q_m$ ratio). It follows 
that ${\rm H}(r_h)$ can approach a constant as $Q\to\infty$ only if $Q^2/r_h^4$ approaches a constant, and this requires $r_h(Q)/\sqrt{Q}$ to approach a constant. Thus $r_h(Q) \sim \sqrt{Q}$ for large $Q$, and an immediate corollary is that 
$\AA(Q)\sim Q$ for large $Q$. 

We now turn to the large-$Q$ behaviour of $M_{\rm ext}(Q)$. From \eqref{Mext} we see that we need to know how 
$\EE(r_h)$ behaves at large $Q$. Recall that 
\be
\EE(r_h) = 
4\pi \int_{r_h}^\infty r^2 {\rm H}(r) dr \, . 
\ee
We now introduce a new integration variable $\lambda$ by setting $r=\lambda r_h$; this yields
\begin{equation}\label{chvar}
\EE(r_h) = 4\pi r_h^3 \int_1^\infty \lambda^2 {\rm H}(\lambda r_h) d\lambda \, .
\end{equation}
Recall again that ${\rm H}(r)$ is the Hamiltonian function $H$ considered as a function of three variables that are all products of $Q^2/r^4$ with dimensionless factors of the angle $\vartheta$. The same is true of ${\rm H}(\lambda r_h)$ but now $Q^2/r^4$ is replaced by $(Q^2/r^4_h)\lambda^{-4}$, which is $Q$-independent for large $Q$ because $r_h\sim \sqrt{Q}$. Moreover, the integral is 
finite (because the integrand is finite at $\lambda=1$ and $H\sim \lambda^{-4}$ as $\lambda\to\infty$) and must be proportional, on dimensional grounds, to the Born tension $T$.  
Therefore, $\EE(r_h) \sim T r^3_h$ for large $Q$.
Using this result in the expression \eqref{Mext} for $M_{\rm ext}$, we see that the leading terms for large $r_h$ are the {\sl two} $r_h^3$ terms, with coefficients that are both positive when $\rho<0$. Since $r_h\sim Q^\frac12$ for large $Q$, we conclude that 
\be
M_{\rm ext}(Q) \ \sim \ Q^\frac32\, ,   
\ee
with a positive coefficient that depends on $\rho$, $G$, $T$ and other dimensionless parameters of the NLED theory (and the angle $\vartheta$ that determines the $q_e/q_m$ ratio). 

To summarise:  {\sl the extreme black hole mass function $M_{\rm ext}(Q)$ grows like $Q^{\frac32}$ for all causal NLED theories}. Remarkably, this result (a consequence of NLED causality) accords with the AdS/CFT expectation that the dimension of large charge operators in four-dimensional CFTs with a $U(1)$ global symmetry grows like $Q^{\frac32}$ \cite{Hellerman:2015nra,Aharony:2021mpc}.

%%%%%%%%%%%%%%%%%%%%%%%%%%%%%%%%%%%%%%%%%%%%%%
\subsubsection{Born-Infeld and its Maxwell limit in AdS}

We shall use the example of Born-Infeld to illustrate the conclusions drawn above for generic causal NLED. 
For the BI black-hole function of \eqref{BH-BI}, the extremality equation is a quadratic equation for $r_h^2$ with the following unique positive solution:
\begin{equation}\label{BIads}
r_h^2(Q) = \frac{(T+|\rho|)}{(8\pi G)|\rho|(2T+\rho|)}\left\{ \sqrt{1+ \frac{|\rho|(2T+|\rho|)}{(T+|\rho|)^2 Q^2_{\rm cr}}
\left(Q^2 - Q^2_{\rm cr}\right)} -1\right\} \, , 
\end{equation}
where $Q_{\rm cr}$ is the critical charge of \eqref{BIcrit}. As in \eqref{BIcrit} the solution for $r_h$ is real and positive iff $Q<Q_{\rm cr}$. The $\rho=0$ solution of \eqref{BIcrit} can be recovered by first expanding the square-root for small $\rho$. 
For $\rho<0$ one finds from \eqref{BIads} that, for large $Q$,  
\be
r^{\rm BI}_h = \left(\frac{T}{|\rho|(2T+|\rho|)}\right)^\frac14 \sqrt{Q} \left\{ 1 + \mathcal{O}(Q^{-1}) \right\}\, . 
\ee
As expected,  $r_h \sim  \sqrt{Q}$. An immediate corollary is
\be
\label{entropiaBI}
\AA^{\rm BI}_{\rm ext}(Q) = \sqrt{\frac{T}{|\rho|(2T+|\rho|)}}\ 4\pi Q \left\{ 1 + \mathcal{O}(Q^{-1})\right\}\, . 
%\AA^{\rm BI}_{\rm ext}(Q) \equiv 4\pi r_h^2(Q) =\frac{16 \pi^{\frac32}}{\sqrt{3\zeta+12}}\,\ell\sqrt{G}\, Q \left\{1+O\left(Q^{-1}\right)\right\}
\ee
A closed-form expression can also be found for $M_{\rm ext}(Q)$, but we give here only its simpler large-$Q$ limit:
\be
\label{masaBI}
M^{\rm BI}_{\rm ext}(Q)= a\, Q^{\frac32}\left\{1+ \mathcal{O}\left(Q^{-1}\right)\right\}\ ,
\ee
where 
\be
a=\frac{8\pi^{\frac34}}{G^{\frac14}\sqrt{\ell}\, (3\zeta+12)^{\frac34}}\, \left\{\frac{2}{\zeta}\, \big[{}_2F_1(-\tfrac34,\tfrac12,\tfrac14;-\zeta)-1\big]-1\right\}\ ,\qquad \zeta= \frac{2|\rho|}{T}
%\frac{3}{4\pi G \ell^2 T}
\ .
\ee
The Maxwell limit of \eqref{BIads} is its $T\to\infty$ limit, which yields 
\be\label{rh2Max}
r_h^2(Q) = \frac{1}{16\pi G|\rho|} \left\{\sqrt{1+ 2(8\pi G)^2|\rho| Q^2} -1 \right\} \, ,  
\ee
which in turn yields
\be
\AA_{\rm ext}^{\rm Max}(Q) = \frac{4\pi Q}{\sqrt{2|\rho|}} \left\{ 1 - \frac{1}{8\pi G \sqrt{2|\rho|}\, Q} + \mathcal{O}(Q^{-2}) \right\}\, . 
\ee
The expression of \eqref{Mext} simplifies for Maxwell
to
\be
M_{\rm ext}^{\rm Max} = \frac{r_h}{2G} + \frac{2\pi Q^2}{r_h} + \frac{4\pi |\rho|}{3} r_h^3\, , 
\ee
and we may now use \eqref{rh2Max} to get an exact expression for $M^{\rm Max}_{\rm ext}(Q)$; its expansion for large $Q$ yields
\be
M^{\rm Max}_{\rm ext}(Q) = \frac{8\pi}{3} |2\rho|^\frac14 Q^\frac32 \left\{ 1 + \frac{3}{\sqrt{2|\rho|} (16\pi G) Q} + \mathcal{O}\left(Q^{-2}\right) \right\}\, .
\ee

%The expressions of \eqref{dmudQ} and \eqref{darea} simplify 
%for Maxwell to, respectively,  
%\be
%Q^2\frac{d\mu(Q)}{dQ} = \frac{r_h^2}{\sqrt{4\pi G}\, \ell^2}\, , \qquad  Q^2 \frac{d (\AA/Q)}{dQ} =\frac{4\pi G \ell^2 r_h^4}{4\pi G \ell^2 Q^2+ 3r_h^4}
%\ee
%As both are positive, we confirm for Maxwell that both  
%$M_{\rm ext}(Q)$ and $\AA_{\rm ext}(Q)$ are super-additive functions for asymptotically-AdS black holes. 

%%%%%%%%%%%%%%%%%%%%%%%%%%%%%%%%%%%%%%%%%
%%%%%%%%%%%%%%%%%%%%%%%%%%%%%%%%%%%%%%%%%%%
\section{Near-extreme black-holes}

Recall that Killing horizons of the black-hole metric \eqref{metric} are solutions of $f(r)=0$, which is equivalent for $r>0$ to 
\be\label{KHeq}
r= 2G\left[M- \EE(r) + \frac43 \pi\rho\, r^3\right]\, . 
\ee
For a black hole there is at least one solution, $r=r_+$, representing the event horizon; its Hawking temperature (in units with $\hbar=1$) is 
\begin{equation}\label{Hawktemp}
  T_H =  \frac{f'(r_+)}{4\pi}\, .   
\end{equation}
An equivalent formula is \begin{equation}\label{Xi}
T_H= \frac{\Xi(r_+)}{4\pi r_+} \,,  \quad \qquad 
\Xi(r) = 1+ 2G\left[\EE'(r) -4\pi\rho\, r^2\right]\, . 
\end{equation}
As a check we can use the Maxwell black-hole function ${\rm H}(r)$ of \eqref{BH-BI} to compute $\EE'(r)$. One then finds, for $\rho=0$, the standard RN result
\be\label{RN-TH}
T^{\rm RN}_H= \frac{1}{4\pi r_+}\left(1-\frac{(4\pi G)Q^2}{r_+^2}\right) \ =\  \frac{r_+-r_-}{4\pi r_+^2} \, , 
\ee 
where the second equality uses a standard RN formula (in our conventions) for the product of the event and Cauchy horizon radii: $r_+r_- = (4\pi G)Q^2$. 

Recall also that an extreme black hole is one for which the event and Cauchy horizons coincide:  
$r_\pm =r_h$, where $r=r_h$ is a solution of both $f(r)=0$ and $f'(r)=0$. An extreme black hole is therefore one with zero Hawking temperature, $\Xi(r_+) =0$, and mass $M_{\rm ext}$ given in terms of $r_h$ by the equation $f(r_h)=0$, which is equivalent to \eqref{Mext}. Consider now a black hole with the same charge $Q$ as an extremal black hole but with a slightly larger mass:
\be\label{nhmass}
M= M_{\rm ext} + \delta M\, . 
\ee
This is now a near-extreme black hole, with an event horizon of radius 
\begin{equation}
 r_+ = r_h + \epsilon  \, , \qquad (0<\epsilon/r_h \ll 1)\, ,   
\end{equation}
and a Cauchy horizon at $r=r_- <r_h$. 
In this case, since $\Xi(r_h)=0$,  \begin{equation}
\Xi(r_+) = 2G\left[\EE''(r_h) -8\pi\rho\, r_h\right] \epsilon + \mathcal{O}(\epsilon^2)\, ,  \end{equation}
and hence 
\begin{equation}\label{THnh}
T_H \ \approx \  \epsilon\, \frac{G\left[ \EE''(r_h) -8\pi\rho\, r_h\right]}{2\pi r_h}\,  .
\end{equation}
This is positive for $\rho\le0$ as a consequence of the NLED causality condition $\EE''>0$; we pass over the dS case here as this requires a different analysis.  For $\rho=0$ and large $Q$ we can use the large $r_h$ approximation for $\EE''$ to get 
\be
T = \frac{2\epsilon}{4\pi r_h^2} + \mathcal{O}(\epsilon^2)
\ee
This is the result obtained directly from \eqref{RN-TH} if 
\be\label{2delta}
r_h - r_-  = \epsilon + \mathcal{O}(\epsilon^2)\, ,   
\ee 
and we shall see below that this relation is true generally.

The displacement $\epsilon$ of the event 
horizon is directly related to the increase in mass above extremality. We may find this relation by using \eqref{nhmass} in \eqref{KHeq} and expanding in powers of $\epsilon$. The zeroth and linear terms are zero because $r=r_h$ solves both $f(r)=0$ and $f'(r)=0$ for $M=M_{\rm ext}$. This leaves us with the equation
\begin{equation}
\delta M \ = \  \frac12\epsilon^2\left[\EE''(r_h) - 8\pi \rho\, r_h\right] + \mathcal{O}(\epsilon^3)\, . 
\end{equation}
Omitting the $\mathcal{O}(\epsilon^3)$ terms we have the following approximate positive solution for 
$\epsilon$:
\begin{equation}\label{epsilon}
\epsilon \ \approx \ \sqrt{\frac{2\, \delta M}{\left[\EE''(r_h) -8\pi\rho\,  r_h\right]}}\, . 
\end{equation}
The negative solution is the value of $r_- -r_h$, which implies \eqref{2delta}. 

Now, using \eqref{epsilon} in \eqref{THnh}, we see that an increase of the mass of an extremal black hole by $\delta M$ leads to a near-extremal RN-like black hole with Hawking temperature
\begin{equation}\label{nhtemp}
T_H \approx \frac{G\sqrt{2\, \delta M\left[\EE''(r_h) -8\pi\rho\, r_h\right]}}{2\pi r_h}\, . 
\end{equation}
For $\rho=0$ and large charge $Q$, this reduces to 
\be\label{nht2}
T_H \approx 
\sqrt{\frac{\delta M}{8\pi^3\sqrt{4\pi G}\, Q^3}}\, , 
\ee
which is a formula that we shall need in the following section. 
%%%%%%%%%%%%%%%%%%%%%%%%%%%%%%%%%%%%%%%%
%%%%%%%%%%%%%%%%%%%%%%%%%%%%%%%%%%%%%%%
\section{Extreme black hole decay}\label{sec:decay}

The super-additivity of $M_{\rm ext}(Q)$ implies that it is {\sl energetically} possible for an extreme black hole of charge $Q$ to decay into any number of smaller-charge extreme black holes, with charges that sum to $Q$; these are the ``daughters'' of the original charge-$Q$ extreme black hole. In the case of two daughters, this possibility is simply a statement of the super-additivity inequality, but the same statement applies to the two daughters, and then to their daughters {\it ad libitum}, so it applies to any number of them. 

We focus initially on asymptotically-flat black holes ($\rho=0$) and (for simplicity) we restrict to electric charge ($q_m=0$) and assume that it is quantised; in this case a ``macrosopic'' extreme black hole is one with a charge $Q$ that is a large multiple of the minimum electric charge. The classical super-additivity properties should continue to apply to these ``macroscopic'' extreme black holes, which then have an entropy proportional to their horizon area given by the semi-classical Bekenstein-Hawking formula.

We also focus on a decay into two daughters. 
This decay releases an energy of $\Delta[M_{\rm ext}]$, which could provide the kinetic energy for the two daughters to separate to a large distance. In this case the total event-horizon area will {\sl decrease}, because of the super-additivity of $\AA_{\rm ext}$, by an amount equal to 
$\Delta[\AA_{\rm ext}]$. This does {\sl not} mean that the total entropy decreases (which would violate the 2nd law of thermodynamics) but it does mean that the  available ``excess'' energy $\Delta[M_{\rm ext}]$ must contribute to the total entropy {\sl at least} the ``missing'' entropy $\Delta[\AA_{\rm ext}]/(4G)$. The simplest possibilty, and probably the one that will allow the largest increase of entropy for some fixed fraction of excess energy, is that this fraction could be absorbed by the daughters. At least one of them would then be a non-extremal black hole. The extra Bekenstein-Hawking entropy could then supply the entropy required to satisfy the 2nd law. 

We shall show later that if the initial extreme black hole has a `large' charge $Q$ then consistency of the laws of thermodynamics requires one of the daughters to have a `small' fixed charge $q$ that does not scale with increasing $Q$. We first investigate this possibility: we suppose that an extreme black hole of charge $Q$ decays into an extreme black hole of charge $q\ll Q$ and a near-extremal black hole of large charge $(Q-q)$. The energy released by this process, the ``excess energy'', is
\begin{equation}
\Delta M\  \approx \ q \frac{d M_{\rm ext}(Q)}{dQ} -M_{\rm ext}(q)\ ,
\end{equation}
and the ``missing'' entropy (again for $\hbar=1$) is
\begin{equation}\label{min-ent}
     \Delta S = \frac{1}{4G} \left\{
    q \frac{d\AA_{\rm ext}}{dQ} - \AA_{\rm ext}(q)\right\}\, .  
\end{equation}
%\cite{Russo:2026vnj}

We pointed out in section \ref{sec:largeQ} that, generically, $r_h\to0$ as $q\to0$. This is also true for RN black holes but $r_h\to 0$ more rapidly for causal NLED. For a given NLED Hamiltonian the extremality equation of \eqref{extremality2} determines $r_h$. Using the small-$r$ power-law behaviour of ${\rm H}(r)$ reviewed in section \ref{sec:prelim}, we can find the function $r_h(q)$ for small charge $q$, as a function of $\nu$ (and $\nu=1$ gives us this function for extreme RN black holes). In this way we find that   
\begin{equation}\label{rh-ratio}
\frac{r_h(q)}{r_h^{\rm RN}(q)} \ \sim\ \left[\kappa(q)\right]^\frac{1-\nu}{2(2\nu -1)}  \qquad  \left( \tfrac12<\nu<1\right)\, ,  
\end{equation}
where we have used that $r^{\rm RN}_h(q)= \sqrt{4\pi G}\, q$. The dimensionless quantity $\kappa$ is the (quadratic) function of charge introduced in section \ref{sec:largeQ}:
\begin{equation}
 \kappa(q) := \left(8\pi G\sqrt{T}\, q\right)^{\!2} \, .   
\end{equation}
We see that the ratio $r_h/r_h^{\rm RN}$ falls to zero as $q\to0$. In this sense, the horizon radius $r_h(q)$ is `anomalously' small for sufficiently small $q$. Recall that only the values $\frac12 \le \nu \le 1$ are possible for causal NLED, and that we are not discussing ``Maxwell-type'' ($\nu=1$) here, except for the RN black holes of Einstein-Maxwell. 

The BI-type cases ($\nu=\frac12$) are an exception because extreme black holes of this type exist only for charge exceeding a ``critical'' charge $Q_{\rm cr} \sim 1/(G\sqrt{T})$. In these cases, we should consider a charge $q$ to be ``small'' if it is not much larger than $Q_{\rm cr}$. Using the exact BI formula \eqref{BIcrit} as a guide, we find that
\be\label{smrhBI}
r_h(q)\ \sim \  T^{-\frac14} \sqrt{q-Q_{\rm cr} }\, ,  
\ee
and hence that $r_h\to0$ as $q\to Q_{\rm cr}$; the horizon radius is again `anomalously' small for small charge because the RN radius remains finite as $q\to Q_{\rm cr}$. Of course, quantum effects will become important as $r_h\to0$; we discuss this in the following secion. 

By definition of the normalized mass-to-charge ratio $\mu$ for extreme black holes, we have 
\be
M_{\rm ext}(q) = \sqrt{\frac{4\pi}{G}}\,  
q\, \mu(q)\, .   
\ee 
Generically,  $\mu(q)\to0$ as $q\to0$. To see why, we again assume the power-law behaviour ${\rm H}(r)\sim r^{-4\nu}$ as $r\to0$. Generically, this leads to 
\be\label{Mextq}
\frac{M_{\rm ext}(q)}{M^{\rm RN}_{\rm ext}(q)} \equiv \mu(q) \ \sim \ \left\{\begin{array}{ccccc}
%\left(G\sqrt{T} [q-Q_{\rm cr}] \right)^\frac12 & & \nu= \tfrac12\, ,  \\
\kappa^\frac14(q) & & \frac12 <\nu<\frac34\, ,  \\
\kappa^\frac{1-\nu}{2(2\nu -1)}(q)
& & \frac34 \leq\nu <  1 \, .  \end{array}\right. 
\ee
Since we know that $\mu(q)<1$ for causal NLED
it follows that the largest possible value of 
$\kappa(q)$ is of order $1$, and it must be significantly less than this for $r_h(q)$ to be `anomalously' small. In this small-charge regime $M_{\rm ext}(q)$ is also `anomalously' small, and hence (generically) negligible. The BI-type ($\nu=\tfrac12$) is an exception because $\mu(q)$ approaches a positive constant as $q\to Q_{\rm cr}$; we reviewed this result for BI in section \ref{sec:largeQ}. Therefore,
$M_{\rm ext}(q)$ is not negligible in these BI-type cases but since $\mu(q)<1$, it is still small.  

We shall further simplify by supposing $Q$ to be sufficiently large that we may use the leading order expressions for $M_{\rm ext}(Q)$ and $\AA_{\rm ext}(Q)$. We now have 
\begin{equation}\label{approx}
   \Delta M \ \approx\   \sqrt{\frac{4\pi}{G}}\,  q\left[1- \mu(q)\right]\, , \qquad 
    \Delta S \ \approx \ 8\pi^2 q\, Q \, . 
\end{equation}
To proceed we shall suppose that a fraction $\gamma$ of the ``excess'' energy $\Delta M$ (made available by the decay) is absorbed (in the process of decay) by the charge-$(Q-q)$ daughter, thereby exciting it into a near-extremal state with an increased entropy equal to the ``missing'' entropy $\Delta S$. The 2nd law is then {\sl just} satisfied; this does not mean that the decay process must be quasi-static because we expect a further increase of entropy associated with the remaining fraction $(1-\gamma)\Delta$ of the excess energy. 

The energy needed to raise the entropy of the large-charge daughter by the amount $\Delta S$ is approximately\footnote{The average temperature during the decay must be less than the final value used here.} given by the first-law
\be\label{1law}
\delta M \ =\  T_{H} \Delta S \, , 
\ee
where $T_H$ is the Hawking temperature of the now near-extremal black hole of charge $(Q-q)$. 
Using  \eqref{nht2} for this temperature (which includes a factor of $\sqrt{\delta M}$) we find (on taking the square of both sides) that
\be
\delta M \ \approx \ \frac{G}{2\pi^2 r_h^3} (\Delta S)^2\, . 
\ee
Recalling now that $\delta M= \gamma \Delta M$, and using the approximate expressions of \eqref{approx} for 
$\Delta M$ and $\Delta S$, we find that
\begin{equation}
\gamma  \ \approx \ \frac{2}{[1- \mu(q)]} 
\left(\frac{q}{Q}\right)\, .
\end{equation}
As discussed above $\mu(q)\approx 0$, typically, but for BI we have $\gamma \sim 25 (q/Q)$, and this fraction can be larger for other BI-type cases. However, the factor of $q/Q$ ensures that $\gamma\ll 1$ typically, and remains small in general for sufficiently large $Q$. This means that the missing entropy can be supplied by a very small fraction of the available excess energy {\sl if this fraction is absorbed by the larger black-hole daughter}. The small-charge daughter can be viewed as a `particle' that can discharge large extreme black holes in the spirit of the WGC conjecture.

As we shall see in the following section, most of the remaining excess energy is accounted for by kinetic energy, although some fraction must go to radiation as the process of decay involves accelerating charges.

%%%%%%%%%%%%%%%%%%%%%%%%%%%%%%%%%%%%%%%%%%%%
%%%%%%%%%%%%%%%%%%%%%%%%%%%%%%%%%%%%%%%%%%%%%
\subsection{Fission and the scaling problem }

One may wonder whether an extreme black hole of charge $2Q$ could undergo fission into two near-extreme black holes of charge $Q$. The answer for large charge $Q$ is that it cannot: this reaction is incompatible with the laws of thermodynamics. To see this, we consider how the various quantities involved in the discussion of extreme black hole decay scale with $Q$. For the ``excess'' energy and ``missing'' entropy we have 
\be
\Delta M \equiv \Delta [M_{\rm ext}] \sim 1/Q \, , \qquad 
\Delta S \equiv \Delta [S_{\rm ext}] \sim Q^2\, . 
\ee 
Notice that $\Delta M\ll M_{\rm ext}(Q)$ for large $Q$, so the non-extremal black-hole daughters (one or both) will become near-extremal. For simplicity  
we suppose that one daughter remains extreme while the other becomes a near-extremal black hole. From the formula of \eqref{nht2} we see that its Hawking temperature is 
\be
T_H \propto \ \sqrt{\Delta M} \, Q^{-\frac32} \ \sim \, Q^{-2}\, . 
\ee 
However, these scalings are incompatible with the first law \eqref{1law} because $T_H\Delta S$ is a constant at large $Q$, whereas $\Delta M$ decreases as $1/Q$. 

The ``problem'' with this fission reaction is that the ``excess'' energy becomes too small at large $Q$ to supply the ``missing'' entropy required by the 2nd law. The same scaling problem prevents any decay of an extreme black hole of large-charge $Q$ into charges that both also large. This obstacle is avoided when one of the two charges remains fixed as the other one becomes large, as in the previous subsection.

%%%%%%%%%%%%%%%%%%%%%%%%%%%%%%%%%%%%%%%%%%%%%%
%%%%%%%%%%%%%%%%%%%%%%%%%%%%%%%%%%%%%%%%%%%%%%%%%%%
\subsection{AdS asymptotics}

We expect the above conclusions for asymptotically-flat black holes to be valid for AdS asymptotics as long as $r_h\ll \ell$ (the AdS radius). However, we may also consider the opposite limit: $r_h \gg \ell$, and we now briefly discuss this.  

It was explained in section \ref{sec:largeQ} that for asymptotically-AdS black holes a large-$Q$ limit is not the same as a large-$r_h$ limit. However, we may use the Maxwell approximation at large $Q$ if we assume that 
\be
T \gg |\rho|\, . 
\ee
In addition, we can now ignore not only $\AA_{\rm ext}(q)$ but also $M_{\rm ext}(q)$ because it is now non-leading for large $Q$. We thus find that 
\begin{equation}\label{dMdS}
\Delta M \ \approx \ 4\pi (2|\rho|)^\frac14 qQ^\frac12\, , \qquad 
\Delta S \ \approx\  \frac{\pi q}{G\sqrt{2|\rho|}}\, , 
\end{equation}
and 
\be
T_H \ \approx \ \sqrt{\frac{3\,G^2(2|\rho|)^\frac54 \delta M }{\pi Q^\frac12}}\, ,  
\ee 
As before we use the 1st law to find $\delta M$; in this case
\be
\delta M \ \approx \ 3\pi(2|\rho|)^\frac14 q^2 Q^{-\frac12}\, . 
\ee
However, $\delta M = \gamma\Delta M$, and using the formula of \eqref{dMdS} for $\Delta M$ we find that 
\be
\gamma \ \approx \  \frac34 (q/Q) \ll 1\, . 
\ee
Again the absorption by the large-charge daughter of a small fraction $\sim q/Q$ of the ``excess'' energy is sufficient to supply the ``missing'' entropy required by the 2nd law.

%%%%%%%%%%%%%%%%%%%%%%%%%%%%%%%%%%%%%%%%%%%%%
\subsection{Repulsive force conjecture}

A close cousin to the WGC is the Repulsive Force Conjecture (RFC). As explained briefly in the Introduction, the natural interpretation of it in the 
Einstein-NLED context is that widely-separated extreme black holes with same-sign charges should repel each other (since this is another manifestation of ``weak gravity'' relative to electromagnetism). To see that this is true, we suppose that two
extreme black holes of positive charges $(Q_1,Q_2)$ and masses $(M_1,M_2)$ are separated by a distance $d$ much larger than the event-horizon radii. The force between them, in the non-relativistic limit of small velocities,  is the sum of the Coulomb and Newton inverse-square law forces. The corresponding potential function is 
\begin{equation}
V(d) = \frac{4\pi Q_1Q_2 - GM_1M_2}{d}\, . 
\end{equation}
Recalling \eqref{mudef}, we may rewrite this as
\begin{equation}
V(d) =  \left[1-\mu(Q_1)\mu(Q_2)\right]\left(\frac{4\pi\, Q_1Q_2}{d}\right)\, . 
\end{equation}
For any causal NLED, the (normalised) mass-to-charge ratio $\mu(Q)$ increases monotonically with $Q$ such that $\mu(Q)\to 1$ as $Q\to\infty$. It follows that $\mu(Q_1)<1$ and $\mu(Q_2)<1$, and hence that $V$ is a {\sl positive decreasing} function of $d$. The force is therefore repulsive. Notice that this force remains repulsive even when the extreme black holes acquire a small additional mass, provided that the normalized mass-to charge ratio remains less than unity. If they each acquire a mass $\delta m$ 
such that $2\delta m=\Delta[M_{\rm ext}]$ then the repulsive force is exactly cancelled. 

We conclude with further details of the simple case of two extreme black holes with the same charge: $Q_1=Q_2=Q$. The long-range potential function is
\begin{equation}
V(d) =  \left[1-\mu^2(Q)\right]\left(\frac{4\pi\, Q^2}{d}\right)\, . 
\end{equation}
Work $W\approx V(r_h)$ must be done (against the repulsive force) to bring the two extreme black holes together (within a distance $d\sim r_h$) from infinity. In a large-charge approximation we have
\begin{equation}\label{largeQ-mu}
\mu(Q)=1-\frac{c}{(8\pi G)^2TQ^{2}}\ + \mathcal{O}\left(Q^{-4}\right)\, ,  \end{equation}
for {\sl positive} constant $c$. It can be seen from \eqref{flatMext} that $c=1$ for Born-Infeld. This gives us, since $r_h \approx \sqrt{4\pi G}\, Q$ for large $Q$,  
\begin{equation}\label{Wsim}
W \approx V(r_h)\  \approx \ \sqrt{\frac{4\pi}{G}} \left(\frac{2c}{G^2T Q}\right)\, . 
\end{equation}
This can be compared with the energy required for fusion of the two extreme black holes of charge $Q$ into a single one with charge $2Q$, which is the energy that would be released by an initial fission process (which could not actually occur because it would violate the second law of thermodynamics):
\begin{eqnarray}
    \Delta M &=&M_{\rm ext}(2Q) -2M_{\rm ext}(Q)\nonumber \\
    &=&\sqrt{\frac{4\pi}{G}}\, 2Q\left[\mu(2Q)-\mu(Q)\right] 
    \nonumber \\
    &\approx & \sqrt{\frac{4\pi}{G}}\, \left(\frac{3c}{2G^2 TQ}\right) \, ,
\end{eqnarray}
where the last line uses \eqref{largeQ-mu}. We see that 
\begin{equation}
W\approx \frac43 \Delta M\, . 
\end{equation}
The fact that $W>\Delta M$, at least in this calculation, may be an indication that we have omitted the effects of a short range attractive force that dominates for $d<r_h$. 

All of the above assumes $\rho=0$. For AdS the non-relativistic force in the centre-of-mass frame now includes a restoring Hooke force, with a potential 
\be
V_\rho = - \frac{4\pi G\rho}{3} \left(\frac{M_1M_2}{M_1+M_2}\right) d^2\, . 
\ee
The presence of this force raises the question of what is meant by the ``decay'' of an extreme black hole in AdS because the daughters may initially be repelled but will eventually be brought back to the region in which the decay occurred. If the time-reverse of the original decay could now reform the initial extreme black hole then it would be misleading to say that any ``decay'' had taken place \cite{Cremonini:2019wdk,Lin:2025wfe}. However, extreme black-hole daughters formed from the decay will accelerate because of the 
forces, repulsive or attractive, and this will lead to electromagnetic radiation (and we should also expect gravitational radiation). Of course, this radiation will also return to the ``starting region'' given the standard reflective boundary conditions at spatial infinity in AdS, but they will not return at the same time as the daughters, so the possibility of a simple time-reverse reaction is not realistic. 
 In this sense, a decay of the kind envisioned should lead to a gas comprising radiation and low-charge black holes. Understanding the final equilibrium state is a challenging problem.

%%%%%%%%%%%%%%%%%%%%%%%%%%%%%%%%%%%%%%%%%%%%%
%%%%%%%%%%%%%%%%%%%%%%%%%%%%%%%%%%%%%%%%%%%
%%%%%%%%%%%%%%%%%%%%%%%%%%%%%%%%%%%%%%%%%%%
\section{Classicality constraints}\label{sec:classicality}

Our classical results for extreme black holes are valid only if the horizon-radius $r_h$ is much greater than the Compton wavelength 
\be
\lambda_C := \hbar/M_{\rm ext}\, . 
\ee
For charge $q$ this general ``classicality'' condition is 
\be\label{class}
r_h(q)\, M_{\rm ext}(q) \ \gg \ \hbar \, .  
\ee
For RN black holes this inequality is equivalent to $4\pi q^2\gg \hbar$, and if we suppose that it is saturated by the minimum charge $q_{\rm min}$ allowed by charge quantisation (the electron charge in any realistic theory) then  $q_{\rm min}^2 \approx \hbar$, and the inequality is satisfied by $q=nq_{\rm min}$ for integer $n$ when $n^2\gg1$. 

To investigate the lower bound on $q$ implied by \eqref{class} for Einstein-NLED extreme black holes we need to examine how $r_h(q)$ and $M_{\rm ext}(q)$ depend on $q$ for `small' $q$. The required results 
(for all but BI-type, which we return to below) are those of \eqref{rh-ratio} and \eqref{Mextq}, respectively. Combining these and using RN results, we have 
\begin{equation}
  r_h(q)\, M_{\rm ext}(q) \sim  q^2  \kappa^{\sigma}(q)\, , \qquad \sigma = \left\{ \begin{array}{ccc} \frac{1}{4(2\nu-1)} && \tfrac12 < \nu < \tfrac34\, ,  \\
\frac{(1-\nu)}{(2\nu-1)} && \frac34 \le \nu <1\, .  \end{array}\right.
\end{equation}
and hence the classicality condition 
\be\label{class1}
q^2 \kappa^\sigma(q) \ \gg \ \hbar\, . 
\ee
Notice that $\sigma>0$. Recall that the ``small-$q$'' assumption used here limits $\kappa(q)$ to be at most of order $1$, and from \eqref{BIBG} we see that this limits the BI-radius $r_{\rm BI}$ to be not much larger than the gravitational Born length $\ell_{gB}$.

Another, and  independent, restriction on results for classical extreme black holes arises from the possibility of quantum gravity corrections to the classical black-hole geometry. These corrections will be small when the length scale associated to dimensionless scalars constructed from the Riemann curvature tensor is much larger than the Planck length $\ell_{Pl} = \sqrt{\hbar G}$. For example, we need $\ell_{Pl}^2 R \ll 1$, where $R$ is the Ricci scalar\footnote{Similar conditions for the square of the Ricci and Weyl tensors are essentially the same.}. The Einstein equations imply that $R\sim G H$, so we need (in the extreme black-hole context) 
\be\label{class-alt}
\hbar\, G^2 {\rm H}(r_h) \ll 1\, . 
\ee 
To examine the implications of this inequality  for small $r_h$, we make use of the small-$r$ power-law assumption for ${\rm H}(r)$ to find the inequality
\be\label{class-alt2}
\frac{r_h^{4\nu}(q)}{G^2T^{1-\nu} q^{2\nu}} \ \gg \ \hbar \, . 
\ee
The small-$r_h$ formula of \eqref{rh-ratio} (and the fact that $r_h^{\rm RN} \sim q$) now yields the following new classicality condition (again excluding BI-type):
\be\label{class2}
q^2 \left[\kappa(q)\right]^{\sigma^\prime}
 \ \gg \ \hbar \, , \qquad \sigma^\prime = \frac{1-\nu}{2\nu-1}\, ,  
\ee
which may be compared with \eqref{class1}. Remarkably, $\sigma^\prime=\sigma$ for 
$\nu \in (\tfrac12,\tfrac34)$ (which are the cases for which the total electromagnetic energy is finite) but $\sigma'> \sigma$ for $\nu\in (\tfrac34,1)$. 

Recall that $\kappa(q)$ is at most of order $1$ as a consequence of our small-$q$ assumption. Let us suppose that for $q=q_0$ we have 
\be
\kappa(q_0) =1\, . 
\ee 
In this case all the classicality conditions discussed above reduce to $q_0^2 \gg \hbar$, and the horizon-radius of an extreme black hole with charge $q_0$ is the same as that of an RN extreme black hole with this charge. We get the `anomalously small'' horizon 
radii (and consequently) entropies for small charge $q$ {\sl only when $\kappa(q)$ is significantly less that $\kappa(q_0)$ }.  
Let us consider 
\be
q =\lambda q_0 \, \qquad \lambda <1 \, ,  \qquad \left(\Rightarrow \kappa(q) = \lambda^2 <1  \right). 
\ee
In this case \eqref{class1} becomes  
\be
q_0^2  \ \gg \ \lambda^{-2(1+\sigma)} \hbar \ > \ \hbar \, ,  
\ee
Even for $\sigma=0$ (the RN case) this is a stronger constraint (naturally since it is equivalent to the RN classicality inequality for a charge $q<q_0$) but
for causal NLED it is `anomalously'  stronger because $\sigma>0$.   At this point we can see that the stronger of the two classicality inequalities \eqref{class1} and \eqref{class2} is the latter  because (as noted above) $\sigma^\prime\ge\sigma$ for all $\nu\in (\tfrac12,1)$. 

There is no difficulty in finding a charge $q_0$ such that $\kappa(q_0)=1$ {\sl and} $q_0^2\gg \hbar$ (at least in the absence of any lower bound on $T$).  Because $\kappa(q)$ is linear in $q^2$ there is a unique $q_0$ for any given NLED theory, but as we vary the Born tension the value of $q_0$ will change so as to keep $Tq^2_0$ fixed: smaller $T$ means larger $q_0$.  Any lower bound on $T$ will impose an upper bound on $q_0$ but one that depends on the NLED theory (specifically, the value of $\nu$). It may be possible to choose a NLED theory to accommodate a given lower bound on $T$, but we do not investigate this possibility here. How small $\kappa(q)$ can be be depends on how large we can choose $q_0$ to be, and if $q_0^2\gg \hbar$ by many orders of magnitude then $\kappa(q)\ll 1$ can be consistent with classicality constraints; however, we make no attempt here to quantify this observation.

%%%%%%%%%%%%%%%%%%%%%%%%%%%%%%%%%%%%
%%%%%%%%%%%%%%%%%%%%%%%%%%%%%%%%%%%%
\subsection{BI-type}

For BI-type ($\nu=\frac12$) black holes we have $M_{\rm ext}(q) \sim q$ because $\mu(q)$ approaches a constant of order $1$,  and for $r_h(q)$ we may use the exact BI formula \eqref{smrhBI} as a guide. 
Since $q > Q_{\rm cr}$, necessarily, we should now interpret ``small-$q$'' as 
\be
q-Q_{\rm cr} \ \ll \   Q_{\rm cr}\, . 
\ee 
In this approximation we find that the general classicality condition \eqref{class} becomes the following particular one:
\be\label{BI-class1}
(G\sqrt{T})^{-\frac32} \sqrt{q-Q_{\rm cr}} \ \gg \ \hbar\, . 
\ee

For the other general classicality condition of \eqref{class-alt} we again have \eqref{class-alt2}, and using the BI formula for $r_h(q)$ as a guide, we find for small $r_h$ the new  BI classicality condition 
\be\label{BIclass2}
(G\sqrt{T})^{-1} (q- Q_{\rm cr}) \ \gg \ \hbar\, .    
\ee
We may rewrite this, for purposes of comparison with \eqref{BI-class1}, as 
\be\label{BI-class2}
\left[\kappa_{\rm BI}(q)\right]^\frac14 
(G\sqrt{T})^{-\frac32} \sqrt{q-Q_{\rm cr}} \ \gg \ \hbar\, , 
\ee
where $\kappa_{\rm BI}(q)$ is the BI analog of the dimensionless function $\kappa(q)$ used above for the generic case:
\be\label{BIclass2-alt}
\kappa_{\rm BI}(q) \sim G^2 T (q-Q_{\rm cr})^2\, . 
\ee
This shows that, for $\kappa_{\rm BI}<1$,  the stronger of the two BI classicality conditions \eqref{BI-class1} and \eqref{BIclass2} is the latter.

%%%%%%%%%%%%%%%%%%%%%%%%%%%%%%%%%%%%%%%%%
%%%%%%%%%%%%%%%%%%%%%%%%%%%%%%%%%%%%%%%%%
\section{Summary and Outlook}

Our main purpose has been to explore the ideas of ``weak gravity'' in the context of Einstein-NLED black holes with NLED causality as the basic physical principle, extending some steps in this direction by Cheung et al. \cite{Cheung:2018cwt} and Abe et al. \cite{Abe:2025vdj} and our own more recent work on Einstein-NLED black holes \cite{Russo:2026vnj}. The initial connection to weak gravity comes from the fact that the mass-to-charge ratio for extreme black holes is a monotonic increasing function of charge, rising to its constant RN value for infinite charge, which implies that this value is lower for any finite charge. The key property that this implies is super-additivity of the extreme mass function; this is the statement that the decay of extreme black holes into two extreme black hole ``daughters'' is (if it can occur) an {\sl exothermic} process.

We have shown here that the area of the event horizon of an extremal black hole is also a super-additive function of the charge. This implies that the entropy of an initial extreme black hole is greater than the sum of the entropies of its extreme black hole daughters; in other words that in any decay of an extreme black hole there is a ``missing'' entropy that must be produced by the ``excess'' energy released by the decay. As black holes have the most entropy for a given amount of energy, we would expect that the energy needed to account for the missing entropy is minimised by assuming that it is absorbed (in the decay process) by one or more of the daughters, thereby increasing their total event-horizon area. 

In cases which could be viewed as typical, the excess energy is insufficient and the hypothetical decay is forbidden by the 2nd law of thermodynamics.
However the decay of a large-charge extreme black hole by emission of a small-charge black hole can be consistent with the laws of thermodynamics. Possible mechanisms for this emission process could, for example, involve the pair-creation of small extreme black holes near the event horizon by the Schwinger effect. Given that it can occur, the example given here is a classical analog of the discharge of extreme black holes required by the WGC.

We have also explored the restrictions imposed by two ``classicality'' inequalities that are required for quantum corrections to be negligible. One is that the event horizon of an extreme black hole must be much greater than the Compton wavelength, and the other is that quantum gravity corrections to the black-hole geometry must be small. Remarkably, we find in some cases (for which black holes have finite electromagnetic energy) that these two conditions yield exactly the same constraints on how small the charge on an extreme black hole can be. 

The Born-Infeld theory is special in many respects and one (shared by similar BI-type theories) is that there are no extreme black holes below a certain ``critical charge''. This fact has played a role in some of our analyses but it is, of course, possible for black holes to have lower charges. When these ``subcritical'' charged black holes evaporate (by Hawking radiation) their event-horizon radius shrinks to zero (at least classically) as their mass becomes equal to the total electromagnetic energy. These Born-particles\footnote{Born's  motivation for his original NLED theory was the possibility of an entirely electromagnetic origin for the mass of charged elementary particles.} are pointlike sub-critical charges at a naked hyperconical timelike singularity of the spacetime geometry, and they could potentially be viewed (in some context yet to be found) as alternative candidates for particles that can discharge extreme black holes.

\section*{Acknowledgements}

JGR acknowledges financial support from  grant PID2025-169343NB-C22 funded by MICIU/AEI/10.13039/501100011033.
%grant 2021-SGR-00041 (Generalitat de Catalunya)

%%%%%%%%%%%%%%%%%%%%%%%%%%%%%%%%%%%%
%%%%%%%%%%%%%%%%%%%%%%%%%%%%%%%%%%%

\appendix
\section{Appendix}

In this appendix we will justify the claim the causality requires the sSEC (the strict version of the SEC), and we use the DEC and sSEC to derive bounds on the number of Killing horizons for all values of the vacuum energy $\rho$.

%%%%%%%%%%%%%%%%%%%%%%%%%%%%%
\subsection{The sSEC as a causality condition}

We first present some simple general arguments that make it plausible that the SEC cannot be saturated. Both the DEC and the SEC are saturated in the $r\to\infty$ limit because both $\Theta(r)$ and $\EE''(r)$ fall to zero as some inverse power of $r$ as $r\to\infty$, but the DEC is saturated by any conformal NLED, for which $\Theta(r)$ is identically zero. Let us write $\EE''(r)=-4\pi r\, J(r)$, where
\begin{equation}
  J(r) := [r{\rm H}' +2{\rm H}]  .
\end{equation}
If would be possible for the SEC $\EE''(r)\geq 0$  to be saturated identically only if the function $J(r)$
is identically zero, but this requires constant $r^2{\rm H}(r)$, which is incompatible with the  existence of a weak-field conformal limit. 

One might think that the SEC could be satisfied asymptotically as $r\to0$ (just as, generically, the DEC is saturated as $r\to\infty$. Consider the BI theory; its black-hole function has the small-$r$ expansion 
\begin{equation}\label{expansion}
    {\rm H}(r) = \frac{\sqrt{T}Q}{r^2}  -T  + \mathcal{O}\left[ \left(T^\frac32/Q\right) r^2\right]  \, . 
\end{equation}
The leading term has an $1/r^2$ singularity, which is the {\sl least singular behaviour as $r\to0$ for any causal NLED} \cite{Russo:2026vnj}.  However, one also finds for BI that 
\begin{equation}
r{\rm H}' +2{\rm H} = -T  + \mathcal{O}\left[ \left(T^\frac32/Q\right) r^2 \right] \, , 
\end{equation} 
which (because the leading $r^{-2}$ terms have cancelled) is finite (and negative in accord with the SEC) but never zero as $r\to0$. For all other ``BI-type'' black-holes for which ${\rm H}(r)\sim r^{-2}$, one similarly finds that the function $[r{\rm H}' +2{\rm H}]$ is dominated as $r\to0$ by the next-to-leading term in ${\rm H}(r)$, which either violates the SEC or satisfies it but never saturates it. This leaves open the possibility that the SEC could be saturated for intermediate values of $r$. This would be excluded if we could prove that $J'(r)>0$
because this is compatible with $J(r)\to 0$ as $r\to\infty$ only if $J(r)<0$ for all finite $r$. 

In fact, it is easy to prove this for purely magnetic black holes if we assume parity invariance. For $E=0$, which implies $P=0$, the Lagrangian causality conditions of \cite{Schellstede:2016zue} reduce 
to the  following conditions on $L(S):= L(S,0)$:
\be\label{schell1}
L_S>0\, , \qquad L_{SS} \ge0 \, , 
\ee
and
\be\label{schell2}
L_S + 2S L_{SS} >0\, .   
\ee
Notice that \eqref{schell2} is not implied by \eqref{schell1} because $S<0$ when $E=0$. 

Since $E=0\,  \Leftrightarrow\,  D=0$ for a parity invariant NLED, the Hamiltonian reduces to a single-variable function $H(s)$, where $s$ is the free-field (magnetic) energy density, and 
\begin{equation}
 s=-S\, , \qquad H(s) = -L(S) \qquad \qquad  (E=D=0), ,   
\end{equation}
From these relations, and then using \eqref{schell1}, we deduce that 
\be
H_s =L_S >0 , \qquad H_{ss} =- L_{SS} <0\, .  
\ee
Similarly \eqref{schell2} implies the Hamiltonian condition 
\begin{equation}\label{Hamcon2}
  H_s + 2sH_{ss} >0 \, ,       
\end{equation}
which is equivalent to 
\begin{equation}
\frac{d}{ds}\left[2sH_s -H\right] >0\, . 
\end{equation}
Using \eqref{stor} we may rewrite this inequality as 
\be
3{\rm H'}(r)+r {\rm H}''(r)=J'(r)>0\ .
\ee
Equivalently,
\begin{equation}\label{sec'}
  \left(\frac{\EE''(r)}{r}\right)' <0\, .
\end{equation}
Similar results are found for the purely electric case ($B=0$) but now one must use the fact that $L(S)$ and $H(s)$ are related by a Legendre transform.
We skip the details as the analysis is very close to the analysis in \cite{Russo:2024ptw} of the relation between Lagrangian and Hamiltonian "CH-functions"  for self-dual NLED.

%%%%%%%%%%%%%%%%%%%%%%%%%%%%%%%%%
\subsection{Bounds on the number of Killing horizons}\label{sec:KHbounds}

Positive zeros of the function $\NN^2(r)$ are Killing horizons (with respect to the Killing vector field $\partial_t$). Equivalently, they are positive zeros of the function 
\begin{equation}
    f(r) := r\NN^2(r) \equiv r -2G\MM(r) - \frac{8\pi G\rho}{3} r^3\, . 
\end{equation}
Let us suppose that $f(r)$ has $N$ positive zeros at $r=\{r_1<r_2 \dots r_n\}$. Then, by Rolle's theorem the function $f'(r)$ has at least one positive zero in each of the $(N-1)$ open intervals $\{(r_i,r_{i+1}); i=1, \dots, N-1\}$ and hence at least $(N-1)$ positive zeros; this function is 
\begin{equation}
    f'(r) = 1 + 2G \EE'(r) - \left(8\pi G\rho\right) r^2\, . 
\end{equation}
Applying Rolle's theorem again, we conclude that the function $f''(r)$ has at least $(N-2)$ positive zeros; this function is 
\begin{equation}\label{fpp}
    f''(r)= 2G\EE''(r) - (16\pi G\rho) r\, . 
\end{equation}

In the (asymptotically-flat) case ($\rho=0$) there are no zeros of $f''(r)$ because $\EE(r)$ is a strictly convex function for any causal NLED and its Hessian $\EE''(r)$ is therefore positive \cite{Hale:2025ezt,Russo:2026vnj}. This result also applies to the (AdS) case (negative $\rho$) because then both terms on the right-hand side of \eqref{fpp} are positive. Therefore, NLED cauality implies 
\begin{equation}
N\le2 \qquad (\Lambda\le0).
\end{equation}

In the asymptotically-dS case\footnote{Carter-Penrose diagrams for the maximal analytic extension 
of asymptotically-dS RN black holes can be found in \cite{Mokdad:2017udm}.}
the equation $f''(r)=0$ is equivalent to 
\begin{equation}\label{dSpp}
    \frac{\EE''(r)}{r} = (8\pi\rho)  \, . 
\end{equation}
%Using \eqref{sfC} we can rewrite this equation as
%\begin{equation}\label{dSpp2}
%   -\left[ r{\rm H}'+ 2{\rm H}\right] = 2\rho\, ,  
%\end{equation}
If $N=3$ is the maximal number of Killing horizons then this equation must have no more than one solution. This will be the case if the left-hand side decreases monotonically with $r$, which is true for any causal theory (at least for non-dyonic black holes) because 
of the causality condition \eqref{sec'}. Thus, 
\begin{equation}
N\le 3 \qquad (\Lambda>0). 
\end{equation}

%%%%%%%%%%%%%%%%%%%%%%%%%%%%%% References %%%%%%%%%%%%%%%%%%%%%%

%\providecommand{\href}[2]{#2}\begingroup\raggedright

%\endgroup

%\bibliographystyle{fullsort}
%\bibliography{etmgbib}

\end{document}